\documentclass[12pt,twoside]{article}   
\usepackage[super,sort,comma]{natbib}

\usepackage{color,soul}

\usepackage{fancyhdr}		

\usepackage[section]{placeins}   %

\usepackage{graphicx}

\makeatletter \renewcommand\@biblabel[1]{$^{#1}$} \makeatother
\newcommand{\cen}[1]{\begin{center} #1 \end{center}}

\usepackage[mathlines]{lineno}

\usepackage{hyperref}
\hypersetup{ colorlinks,
    citecolor=blue,
    filecolor=blue,
    linkcolor=blue,
    urlcolor=blue
}

\usepackage{xcolor}

\definecolor{gray}{rgb}{0.6,0.6,0.6}
\definecolor{red}{rgb}{0.85,0,0}
\definecolor{green}{rgb}{0,0.85,0}
\definecolor{blue}{rgb}{0,0,0.85}
\definecolor{beige}{rgb}{0.92,0.87,0.78}
\usepackage[all]{hypcap}    
\usepackage{tabularray}
\usepackage{amsmath}
\usepackage{subcaption}
\usepackage{verbatim}

\begin{document}

\begin{titlepage}

\cen{\sf {\Large {\bfseries Investigation on the radiobiological effects of BNCT for the construction of an accelerator-based BNCT facility } 

\vspace*{10mm}
Laura Bagnale\textsuperscript{1,2}, 
Ian Postuma\textsuperscript{3,4},
Silva Bortolussi\textsuperscript{3,4},
Francesca Fede\textsuperscript{2,6},
Lorenzo Manti\textsuperscript{1,2},
Valerio Vercesi\textsuperscript{3,4},
Dimitris Visvikis\textsuperscript{5},
Serena Fattori\textsuperscript{7},
Konstantinos P. Chatzipapas\textsuperscript{6}
}

1 - Department of Mathematics and Physics, University of Campania "Luigi Vanvitelli", Caserta, Italy\\
2 - National Institute of Nuclear Physics (INFN), Naples Unit, Italy\\
3 - Department of Physics, University of Pavia, Pavia, Italy\\
4 - National Institute of Nuclear Physics(INFN), Pavia Unit, Italy\\
5 - LaTIM, INSERM, University of Brest, Brest, France \\
6 - Department of Physics, University of Naples Federico II, Naples, Italy\\
7 - National Institute of Nuclear Physics (INFN), LNS Unit, Catania, Italy\\
8 - Department of Radiation Science \& Technology, Delft University of Technology, Delft, Netherlands\\
\vspace{5mm}
}

\pagenumbering{roman}
\setcounter{page}{1}
\pagestyle{plain}
Serena Fattori and Konstantinos P. Chatzipapas are joint senior authors. 

\vspace*{15mm}
\textbf{Acknowledgements}

This work has been supported in the period 2024/2025 by Commissione Scientifica Nazionale 5 (CSN5) of Instituto Nazionale di Fisica Nucleare with the project GEANT4-INFN. This work was funded by the National Plan for NRRP Complementary Investments (PNC, established with the decree-law 6 May 2021, n. 59, converted by law n. 101 of 2021) in the call for the funding of research initiatives for technologies and innovative trajectories in the health and care sectors (Directorial Decree n. 931 of 06-06-2022) - \textbf{project n. PNC0000003 - AdvaNced Technologies for Human-centrEd Medicine (project acronym: ANTHEM)}. Financial support was also provided by the Dutch of Climate Policy and Green Growth-KGG (Grant/Award Number:1300033255). This work reflects only the authors’ views and opinions, neither the Ministry for University and Research nor the European Commission can be considered responsible for them.

\end{titlepage}


\begin{abstract}
Background: Boron Neutron Capture Therapy (BNCT) is  distinguished from other radiotherapy modalities by its selectivity, which is based on biochemical targeting rather than geometric beam modulation. One of the most widely used carrier drugs in BNCT to transport boron into cells is BPA (boronophenylalanine), an amino acid compound capable of delivering one $^{10}B$ atom across the tumour cell membrane. Knowledge of the boron micro-distribution at the tissue level is therefore essential, as it directly influences the biological effectiveness of the treatment.
Purpose: The purpose of this work is to use Geant4-DNA, the track-structure extension of the Geant4 Monte Carlo toolkit, to model and quantify radiobiological damage at the DNA level induced by BNCT-relevant radiation. The goal is to provide a quantitative estimation of DNA damage in terms of the number of double-strand breaks (DSBs), their spatial distribution and the degree of lesion complexity. 
Methods: BNCT irradiation results in a mixed radiation field, with individual components that vary in LET and biological effectiveness. To decouple these effects, simulations were performed for each component (neutrons, $\alpha$ particles, lithium ions, and protons) treated as isolated primary sources. Individual simulations were conducted with the particle sources positioned in distinct cellular regions, namely the nucleus, the cytoplasm, and the extracellular medium. This simulation approach aimed to reconstruct a realistic BNCT scenario, in which the heterogeneous boron distribution affects the particles' generation sites and, ultimately, the yield of DSBs produced. The validation procedure includes cell irradiation with neutrons at the TRIGA Mark II reactor in Pavia. 
Results: DNA damage quantification results show that contributions from particles generated in the extracellular region are minimal, consistent with the low probability of inducing nuclear DNA damage at these distances. Secondary protons contribute only moderately, due to their lower LET compared to the direct products of the BNCT reaction. The weighted sum of DNA damage induced under BNCT conditions shows agreement with available experimental data. 
Conclusions: This study provides a first innovative model that can provide reliable predictions of BNCT-induced DNA damage. The methodology developed here can be extended to incorporate more realistic cellular geometries, complex boron biodistribution models, and patient-specific irradiation conditions.
\end{abstract}

\section{Introduction}

Boron Neutron Capture Therapy (BNCT) is  distinguished from other radiotherapy modalities by its selectivity, which is based on biochemical targeting rather than geometric beam modulation. The treatment consists of selectively enriching tumour cells with boron-10 ($^{10}B$) ~\cite{kumada2023}. The high cross-section of thermal neutron capture by $^{10}B$ triggers the release of two high LET (Linear Energy Transfer) particles, an $\alpha$  and a $^{7}Li$ ion, directly into the cell~\cite{coderre1999radiation}. In 93.7 \% of interactions, the $^{7}Li$ ion is produced in an excited state with an energy of 0.84 MeV, and subsequently emits a 478 keV photon. The energy of the accompanying $\alpha$ particle is 1.47 MeV. Both $\alpha$ and Li-ion are highly ionising particles, that deposit all their energy within a range of approximately 10 $\mu m$, which is comparable to the mean cell diameter.  Because of both the high LET and the short range, the effectiveness of BNCT~\cite{suzuki2020boron} relies primarily on the accurate delivery of the boron pharmaceutical close to or within the tumour cells, rather than the intrinsic radiosensitivity of healthy cells\cite{IAEA-TecDoc2023}. 

Today, one of the most widely used carrier drugs in BNCT to transport boron into cells is BPA (boronophenylalanine), an amino acid compound capable of delivering one $^{10}B$ atom across the tumour cell membrane. Knowledge of the boron micro-distribution at the tissue level is therefore essential, as it directly influences the biological effectiveness of the treatment.
In clinical practice, this effectiveness is commonly quantified using the Compound Biological Effectiveness (CBE) factor. Originally introduced by Morris et al.~\cite{morris1994response}, the CBE accounts for both the Relative Biological Effectiveness (RBE) of high-LET particles and boron localization effects~\cite{coderre1997boron}. Essentially, the CBE represents the ratio of the dose delivered by a reference radiation to that delivered by boron to achieve an equivalent biological effect.
Each boron compound has a distinct CBE value, which also varies across different tissues and cell lines~\cite{coderre1999radiation}. Despite its widespread use and continuous refinement, the CBE does not explicitly account for the complex interplay between boron microdistribution, cellular morphology, and the spatial distribution of ionizing radiation at the microscopic level~\cite{fukuda2021response}. 
This limitation highlights the need for more detailed microdosimetric approaches capable of linking energy deposition patterns to biological damage. Recent studies \cite{monti2023optimizing} have confirmed that a $^{10}B$ concentration of  $\geq{20}$~ppm is necessary to achieve therapeutic effectiveness, along with a tumour-to-normal tissue ratio of $\geq{3} $. 
 
DNA is the primary biological target in radiotherapy, both for the inactivation of malignant cells and for the preservation of healthy tissue through efficient repair mechanisms. Among the various types of DNA lesions, Double-Strand-Breaks (DSBs) are the most critical, as they are notoriously difficult to repair and are strongly associated with clonogenic cell death.
In the context of BNCT, the induction of DSBs is strongly influenced by the subcellular distribution of boron. As already demonstrated, BPA does not distribute uniformly, and the local boron concentration determines the number of nuclear reactions and the subsequent production of secondary ions. Consequently, regions with higher boron densities are more likely to experience DSBs, linking the microscopic boron biodistribution directly to the biological effectiveness of the treatment.

It is well known that ions produced close to the nucleus can induce an important amount of damage~\cite{carter2018complex}. To accurately assess the efficacy of BNCT in terms of DNA damage, it is necessary to determine the origin sites of these charged particles. Currently, several techniques are used to reconstruct boron biodistribution maps as accurately as possible. Typically, these maps are based on the post-processing of imaging data following treatment. Some of them, such as neutron autoradiography and  Inductively Coupled Plasma Optical Emission Spectroscopy/Mass Spectrometry (ICPOES/ICP-MS)\cite{portu2015inter,portu2016experimental} are used to measure the $^{10}B$ microdistribution in the cell's nucleus and cytoplasm, using macroscopic samples. Another technique, Secondary Ion Mass Spectrometry (SIMS) \cite{chandra2008quantitative}, is used to measure boron concentration at the subcellular level. 

Alternatively, UV-C autoradiography  is implemented to produce an “imprint” of cells grown on a polycarbonate detector, by exposing the detector to UV-C light (254 nm wavelength)\cite{portu2023enhanced}. Optimization of this technique has led to quantitative results on the actual concentration of boron. However, estimation of the concentration is necessary but not sufficient; it is also crucial to understand the spatial distribution of boron and its proximity to the cell's sensitive targets. Studies are being conducted in various laboratories producing promising data through \textit{in-vivo} experiments on animal models ~\cite{marcaccio2025towards, wu2025optimization}.

In the optimal BNCT scenario, boron accumulates exclusively in the tumour cells generating charged particles ($\alpha$ and Li-ions) that selectively damage those cells. Despite progress in enhancing drug carriers, further optimization of targeted delivery remains necessary~\cite{murilla2025boron}. In BNCT, the absorbed dose results from a mixed radiation field consisting of four main components~\cite{pedrosa2025neutron}. The capture of thermal neutrons by boron triggers the $^{10}B$(n,$\alpha$)$^{7}Li$ reaction, releasing an $\alpha$ particle and a $^{7}Li$-ion. The total field also comprises photons in the neutron beam, photons produced by neutron capture on hydrogen, and 583 keV protons generated by the neutron capture reaction on tissue nitrogen. A final component is induced by the elastic scattering of fast neutrons with hydrogen atoms, . They can be scattered, resulting in proton recoils. Their contribution is low and has been neglected in this work. The isotropic direction of the particles generated by nuclear reactions makes it almost impossible to predict where secondary particles will be generated. However, these particles play an important role, contributing significantly to the dose absorbed in healthy tissue~\cite{IAEA-TecDoc2023}. 
In the optimal BNCT scenario, boron accumulates exclusively in the tumour cells generating charged particles ($\alpha$ and Li-ions) that selectively damage those cells. Despite progress in enhancing drug carriers, further optimization of targeted delivery remains necessary~\cite{murilla2025boron}. In BNCT, the absorbed dose results from a mixed radiation field consisting of four main components~\cite{pedrosa2025neutron}. The capture of thermal neutrons by boron triggers the $^{10}B$(n,$\alpha$)$^{7}Li$ reaction, releasing an $\alpha$ particle and a $^{7}Li$-ion. The total field also comprises photons in the neutron beam, photons produced by neutron capture on hydrogen, and 583 keV protons generated by the neutron capture reaction on tissue nitrogen. A final component is induced by the elastic scattering of fast neutrons with hydrogen atoms. They can be scattered, resulting in proton recoils. Their contribution is low and has been neglected in this work. The isotropic direction of the particles generated by nuclear reactions makes it almost impossible to predict where secondary particles will be generated. However, these particles play an important role, contributing significantly to the dose absorbed in healthy tissue~\cite{IAEA-TecDoc2023}. 
In the optimal BNCT scenario, boron accumulates exclusively in the tumour cells generating charged particles ($\alpha$ and Li-ions) that selectively damage those cells. Despite progress in enhancing drug carriers, further optimization of targeted delivery remains necessary~\cite{murilla2025boron}. In BNCT, the absorbed dose results from a mixed radiation field consisting of four main components~\cite{pedrosa2025neutron}. The capture of thermal neutrons by boron triggers the $^{10}B$(n,$\alpha$)$^{7}Li$ reaction, releasing an $\alpha$ particle and a $^{7}Li$-ion. The total field also comprises photons in the neutron beam, photons produced by neutron capture on hydrogen, and 583 keV protons generated by the neutron capture reaction on tissue nitrogen. A final component is induced by the elastic scattering of fast neutrons with hydrogen atoms, resulting in recoil protons. Their contribution is minimal and was neglected in this work. The isotropic emission of the particles generated by nuclear reactions makes it challenging to predict where secondary particles will be generated. However, these particles contribute significantly to the dose absorbed in healthy tissue~\cite{IAEA-TecDoc2023}. 

This study incorporates the contribution of the above-described components, using an innovative \textit{in-silico} approach that reproduces in detail the complex post-irradiation cascades providing a predictive tool for BNCT evaluation and optimization. In addition, this study aims to predict the yield of induced DSBs by considering the boron concentration not only inside the cell but also in the surrounding microenvironment. By estimating the spatial distribution and the concentration of the of boron compound, both the expected DSB frequency and the corresponding absorbed dose were evaluated at the cellular level. The DSB yield is estimated using track-structure Monte Carlo simulations, allowing us to relate microscopic energy deposition patterns to DNA damage formation. Such track structure models have evolved into state-of-the-art tools to investigate the mechanisms of interaction between ionizing radiation and biological matter. Simulation results are then compared with available experimental data to assess the predictive capability of the model.
Furthermore, first assessments of radiobiological DNA damage were obtained from simulations at the cellular level. The interaction between charged particles and the cell was reproduced, using boron concentration factors derived from previous experiments~\cite{marcaccio2025towards}. Experimental data were used to benchmark the proposed computational predictive tool, enabling the optimization of future irradiation procedures (experimental or clinical). To enhance the scientific understanding of cellular damage induced by ionizing radiation, it is essential to develop detailed mechanistic models of radiation-tracking structures both inside and outside the cell~\cite{nikjoo2006track, Nikjoo20163, Chatzipapas2025e70089}. The novelty of this study lies in the calculation of the biological effect induced not only by the products of the boron neutron capture reaction, but also by secondary particles produced in the extracellular area by other interaction mechanisms.

\section{Materials and Methods}
 The "moleculardna" application, an advanced example included in the public release of Geant4, serves as the fundamental model for the simulations in this study. However, the code has been extensively modified to incorporate new capabilities, such as the modeling of intra- and intercellular volumes integrated with specific particle geometries. To reproduce the cumulative effect of the mixed radiation field characteristic of BNCT, weighting factors were introduced to account for the differences in subcellular boron concentration. The spatial origin of $\alpha$ and lithium ions depends on neutron capture reaction site, which in turn is governed by the boron distribution at the cellular level. Previous experiments have demonstrated that for specific cell lines, boron does not distribute uniformly inside the cell, often showing preferential accumulation within the nucleus~\cite{sato2018microdosimetric,teng2023correcting}. This behaviour is particularly relevant because it significantly affects the distribution of energy deposition and, consequently, the accumulation of absorbed dose within individual cells. Wu et al. show that the concentration of boron in the nucleus is approximately double that in the cytoplasm, and this is the approach followed in this study. 
 In Table~\ref{tab:sim_parameters} the parameters used to classify the damage are presented.

\begin{table}[htbp]
\centering
\caption{Simulation parameters implemented in this study to setup the quantification and classification of damage induced by direct and indirect sources.}.
\label{tab:sim_parameters}
\begin{tblr}{colspec={|X[1.2,c,m]|X[3,c,m]|X[1.2,c,m]|}, hlines, width=\linewidth}
Parameter & Description & value \\ [3pt]
Physics List & Physical and interaction models to describe particle transport and interactions with matter & Geant4-DNA Option 4  \\ [3pt]
Direct range & Maximum distance within which a direct interaction between the radiation track and the DNA target is considered to induce damage & 2 \AA   \\ [3pt]
Indirect range & Distance from the DNA structure beyond which reactive species (radicals) are no longer followed & 9 nm  \\ [3pt]
Minimum energy threshold for a break & Minimum deposited energy value required for direct DNA damage & 5 eV   \\ [3pt]
Maximum energy threshold for a break & Maximum deposited energy value required for direct DNA damage & 37.5 eV   \\ [3pt]
\end{tblr}
\end{table}
 
 To accurately model the mixed radiation field relevant to BNCT, this study used individual beam data and applied weighted factors, as proposed by Wu et al. which depend on the $^{10}B$ intra-cellular distribution. In the following paragraphs, the innovative approach for simulating the interaction of BNCT irradiation with a single cell is presented. Section \ref{II.A} describes the parameters and models applied within the Geant4-DNA toolkit to design the cell geometry and to parameterize the simulation environment. Section \ref{II.B} details the experimental procedure used to generate the data for validating the computational models. Sections \ref{II.C} and \ref{II.D} explain the modifications made to the "moleculardna" source code to design and simulate the particle sources both within and surrounding the cell.

\subsection{Model of a human cell}\label{II.A}

\begin{figure}[ht]
    \centering
    \includegraphics[width=.50\textwidth]{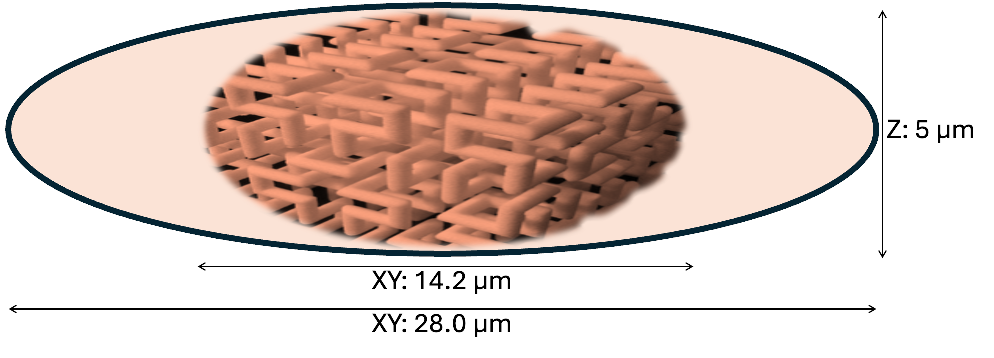}
    \caption{A sketch of human cell geometry implemented in the “molecularDNA” released in June 2022 as a Geant4 advanced example. Both the cytoplasm and the cell nucleus are considered to be made of liquid water. The cell is placed in vacuum. The particle source is 3 $\mu$m distant placed from the cell~\cite{Chatzipapas13022023}.}
    \label{fig:humanCell}
\end{figure}

 Figure~\ref{fig:humanCell} shows the default human cell geometry implemented in the publicly released version of the "moleculardna" example. Although this geometry comprises several components, the material of the entire area is assumed to be homogeneous liquid water, a convenient assumption for investigating physical interactions, water radiolysis and the reaction and  diffusion of chemical species. The cellular geometry is an ellipsoid with semi-axes of $7.1 \mu m \times  2.5 \mu m \times 7.1 \mu m$, as shown in Figure \ref{fig:humanCell}~\cite{Chatzipapas13022023}.
 
Inside the cell, a smaller ellipsoid is centered to model the nucleus, which contains the helical double strand of DNA, organized according to a continuous Hilbert curve, representing approximately 6.4 Gbp~\cite{international2004finishing}. Subsequent developments have refined both fractal-based geometries and mechanistic models of radiation-induced damage~\cite{lampe2018mechanistic, lampe2018mechanistic2, shin2021geant4, sakata2021performance, sakata2023prediction, Chatzipapas2024104839}. Such developments have enabled the simulation of the physico-chemical stage of water radiolysis and the production of radiation-induced free radicals that are highly toxic to DNA. In Figure~\ref{fig:humanCell}, the cell configuration, including the cytoplasm volume, is visible, as well as the nucleus with the Hilbert curve.  

\subsection{LENA mixed field irradiation}\label{II.B}
This study includes experimental data produced using a mixed radiation field, as occures during BNCT. These experiments were performed in Pavia, where samples of MCF-10A cells were irradiated with gamma rays, epithermal and fast neutrons, at the thermal column of the TRIGA Mark II research reactor at LENA (Laboratorio di Energia Nucleare Applicata), University of Pavia, Italy~\cite{elia2024fluorescence}. The facility consists of an air channel (40 × 20 × 100 cm$^{3}$) surrounded by graphite to facilitate neutron thermalization; it is shielded by two bismuth walls to absorb the unwanted, non-selective gamma radiation from the reactor core ~\cite{bortolussi2018neutron}. The entire reactor was modeled using Monte Carlo for Neutron Particle (MCNP), and the results were validated experimentally ~\citealp{bortolussi2007thermal}. The experimental protocol involved a six-well plate containing human mammary epithelial (MCF10A) cells inside the thermal column of the reactor in the irradiation position, where the thermal neutron flux is approximately \(8 \cdot 10^{7}\) \(cm^{-2} s^{-1}\) at 1 kW. Assuming a boron uptake of 30 ppm, the samples were irradiated to a dose of 0.5 Gy, corresponding to the reactor power of 5 kW. Specific irradiation parameters used in the experiment are summarized in Table~\ref {tab1}. Cells were modeled as a uniform 10 $\mu$m thick layer under 0.5 cm of culture medium, by using MCNP, incorporating specific cell nucleus material compositions. Computational dosimetry was obtained by transporting all secondary particles generated by the mixed radiation field within the cell layer ~\cite{viegas2021detailed}. Cells irradiated with photons only served as the boron-free reference radiation for the construction of survival curves. 

\parskip 8mm
\begin{table}[ht]
\centering
\caption{\label{tab1}Irradiation parameters used during the experimental procedure and the number of foci induced by 0.5 Gy of absorbed dose~\cite{Fede2024invitro}.} 
\begin{tblr}{colspec={|X[1,c,m]|X[1,c,m]|X[1,c,m]| X[1,c,m]|X[1,c,m]|}, hlines}
    neutron flux & absorbed dose & reactor power & boron uptake & Foci Assay \\
    \(8 \cdot 10^{7}\) \(cm^{-2} s^{-1}\)  & 0.5 Gy  & 5 kW & 30 ppm & 19 $\pm\ 1$  \\
\end{tblr}
\end{table}

The reaction rate estimation for this experiment was determined, as reported in Table~\ref{tab2}.

\begin{table}[ht]
\centering
\caption{\label{tab2} Reaction rates calculated by simulations with MCNP to evaluate absorbed dose in cells.}
\begin{tblr}{colspec={|X[1,r,m]|X[1,l,m]|X[1,l,m]|}, hlines}
Mixed field components & Reaction Rate values (\( s^{-1} \cdot g ^{-1} \cdot kW ^{-1} \cdot ppm^{-1}\))  & Absorbed Dose (\(Gy \cdot s^{-1} \cdot g ^{-1}  \cdot kW ^{-1}\)) \\
Boron component      & \(1.56 \cdot 10^{4}\) &  \(5.07 \cdot 10^{-6}\) \\
Nitrogen component   & \(1.22 \cdot 10^{5}\) &  \(8.56 \cdot 10^{-6}\) \\
\end{tblr}
\end{table}

By combining the reaction rates with the 30 ppm boron concentration, the primary source particle numbers were calculated for each cellular region. Additional factors considered in this calculation included: an irradiation time of 10 minutes, a reactor power of 5 KW, the boron concentration factors for nucleus and cytoplasm ~\cite{marcaccio2025towards} and the respective volumes of each cell region. Results are shown in Table~\ref{tab3}, which reports the mean number of source particles necessary to generate the different types of DNA damage (shown in Table \ref{tab:combined_weighted} for the different cell volumes). The mean particle numbers generated from the boron reaction are \(5.91 \cdot 10^{-1}\) in the nucleus, \(4.27 \cdot 10^{-1}\) in the cytoplasm, and \(5.82 \cdot 10^{-1}\) from the external volume, with a total of\(5.30\) for the entire simulated region.

\begin{table}[ht]
\centering
\caption{\label{tab3} Mean number of source particles calculations for different cell volumes, for 5 kW reactor power, 10 minutes irradiation time, 30 ppm of boron concentration. The Nucleus, Cytoplasm and Extracell volumes are refereed to the $\alpha$  and lithium particles. The Extra - Intra cell volume is referred to protons only.}
\begin{tblr}{colspec={|X[1,r,m]|X[1,c,m]|X[1,c,m]|}, hlines}
Volume & Source particles & Particle \\
Nucleus              &  \(5.91 \cdot 10^{-1}\) & $\alpha$, Li  \\
Cytoplasm            &  \(4.27 \cdot 10^{-1}\) & $\alpha$, Li  \\
Extracell            &  \(5.82 \cdot 10^{-1}\) & $\alpha$, Li  \\
Extra - Intra cell   &  \(5.30\) & p\\
\end{tblr}
\end{table}

\subsection{Inter and intra-cell sources}\label{II.C}

The neutron capture reaction \(^{10}B\)(n,$\alpha$)\(^{7}Li\) occurs with a high cross section of 3840 barns at thermal neutron energies. The resulting $\alpha$ particles and lithium ions exhibit high ionization densities and short ranges in biological tissues (approximately 9 and 5 \(\mu\)m, respectively). Consequently, they deposit the majority of their energy inside the cell, where the reaction takes place. However, the interaction of neutrons with other elements in the tissue causes the formation of other radiation components characterized by different LETs, which contribute to the absorbed dose in both cancerous and healthy cells. The hydrogen that is naturally present in tissues triggers the thermal neutron capture reaction, \(^{1}H\)(n,$\gamma$)\(^{2}H\), releasing a 2.2 MeV gamma photon. This reaction occurs stochastically both inside and in the area surrounding the surrounding microenvironment of the cells. The same applies to the capture of thermal neutrons by nitrogen, another natural component of biological material. This reaction, \(^{14}N\)(n,p)\(^{14}C\), produces a 580 keV proton inside and around every single cell.

To analyze the contribution to the dose from particles generated in different cellular volumes, this study introduces three sets of individual simulations that incorporate different source models, placed in dedicated areas of the cell's environment: the nucleus, the cytoplasm, and the intercellular region.

It is well known that a large fraction of the boron compound accumulates in the nucleus, with the remaining portion distributed in the cytoplasm~\cite{teng2023correcting, sato2018microdosimetric}. Accordingly, the source geometry for the helium and lithium ions includes both nucleus and cytoplasm. Based on the relative concentration of boron in and around the cells, a quantitative estimation of the induced damage can be calculated using the proposed simulation scheme. To simulate the particles originating in the cytoplasm, a source volume corresponding to the cell was used, from which the nuclear volume was subtracted (as detailed in the dedicated section on the cytoplasm source).The proton source is distributed around the cell, with particles generated and emitted isotropically.

\subsubsection{Nucleus source} 
\begin{figure}[ht]
    \centering
    \includegraphics[width=.50\textwidth]{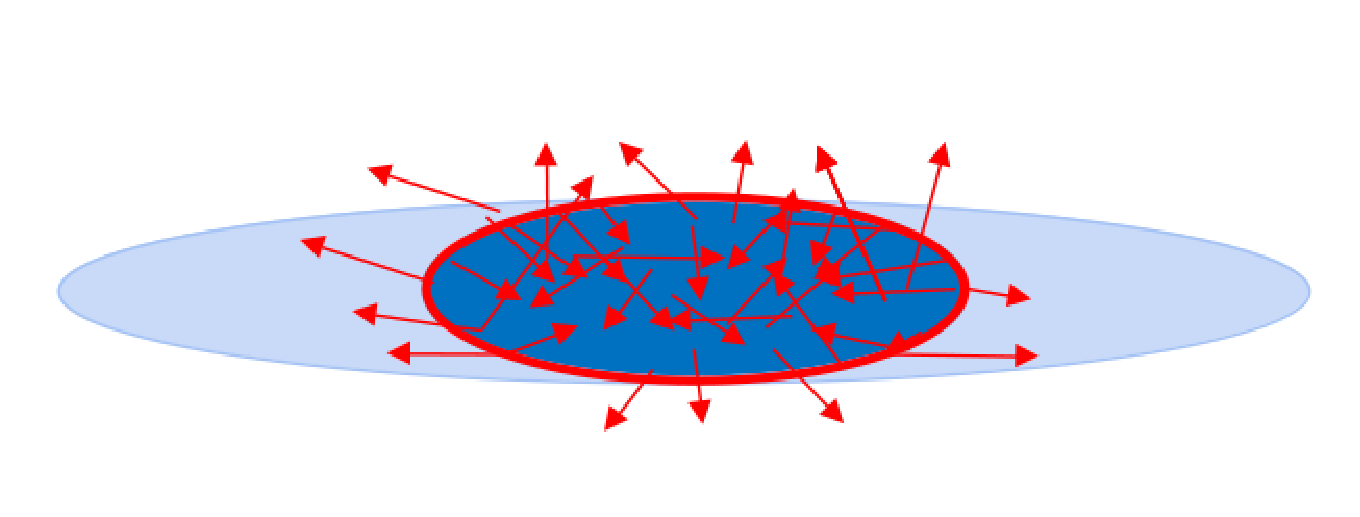}
    \caption{A sketch of the particles source coincidente with the nucleus volume}
    \label{fig:nucleusSource}
\end{figure}

To evaluate the damage produced by particles originating in the cell nucleus following the boron-neutron capture reaction, an ellipsoidal source was defined to be coincident with the nucleus. The semi-axes of the ellipsoid are $ 7.1 \mu m \times 2.5 \mu m \times 7.1 \mu m$, same as the nucleus. Particles are generated randomly inside the volume and are emitted isotropically, as shown in Figure~\ref{fig:nucleusSource}.

This simulation is performed for both 1.47 MeV $\alpha$ particles and 840 keV lithium ions, as dictated by the underlying reaction theory ~\cite{jin2022review}. 

Due to the high LET of the emitted particles, simulations were performed using 100 primary particles per run. This number was selected based on preliminary tests showing convergence of the scored quantities and stable statistical uncertainties. The resulting uncertainties for the DSB yield and absorbed dose are reported in the Results and Discussion section.
As previously mentioned, the frequency of reactions inside the nucleus is determined by the concentration of $^{10}B$ in that specific cellular region. In this case, 80\% of the boron compound was allocated to the nucleus. To incorporate this distribution, a weighting factor was introduced, the details of which are provided in section \ref{Results}.

\subsubsection{Cytoplasm source}
\begin{figure}[ht]
    \centering
    \includegraphics[width=.50\textwidth]{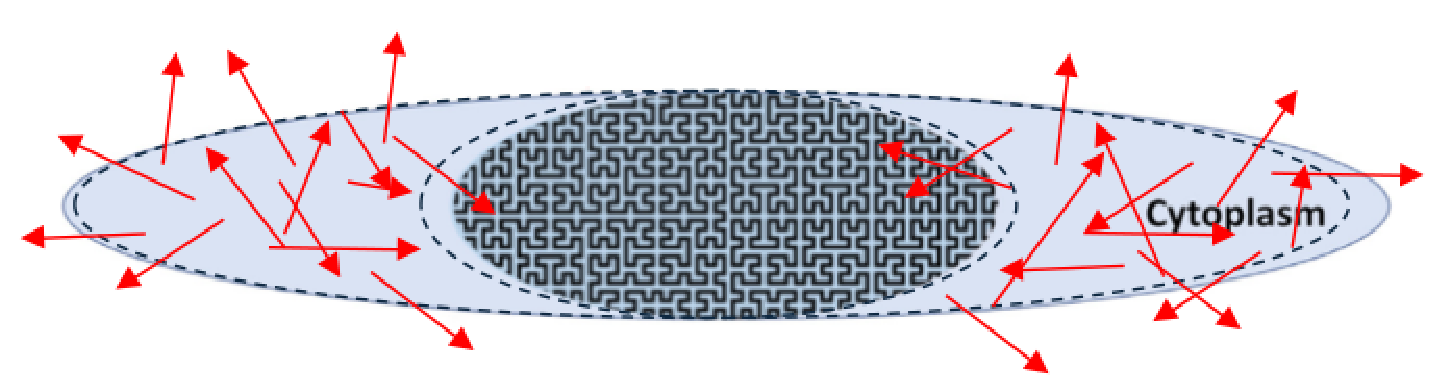}
    \caption{A sketch of the particles source coincident with the cytoplasm volume.}
    \label{fig:cytoplasmSource}
\end{figure}

The source code of the "moleculardna" was modified to introduce a volume source covering the entire cytoplasm, and excluding the production of particles in the nucleus. By using the "gps/confine" Geant4 command, it is possible to limit the generation of particles to a region of interest, while excluding the rest of the geometry. Specifically, a new volume was developed to represent a hollow ellipsoid whose outer boundary is coincident with the edge of the cell and whose inner boundary matches the nucleus. The proposed model is presented in two dimensions in Figure~\ref{fig:cytoplasmSource}, where dotted lines represent the boundaries of the hollow ellipsoid, designed to exclude the nucleus from particle production..

\subsection{Intercellular source}\label{II.D}

To create the intercellular source geometry, modifications were made to the source code to include a larger volume surrounding the entire cell. This choice is motivated by the fact that reaction products, even when generated outside the nucleus or the cell, can still reach the nucleus and induce DNA damage due to their finite range in biological tissue. In particular, protons, which have a significantly longer range compared to $\alpha$ particles and lithium ions, can travel several micrometers and therefore have a high probability of reaching the nucleus even when produced in the surrounding medium.

The semi-axes of the ellipsoid were fixed at 16.8 $\mu$m based on the maximum range of $\alpha$ and lithium ions and their probability of reaching the nucleus when generated in the extracellular region. Considering a nucleus semi-axis of 7.1 $\mu$m, the external ellipsoid semi-axis was defined by adding the alpha particle range to the nuclear dimension along the x and z directions, while keeping the original 2.6 $\mu$m semi-axis along the y direction.

\begin{figure}[ht]
    \centering
    \includegraphics[width=.50\textwidth]{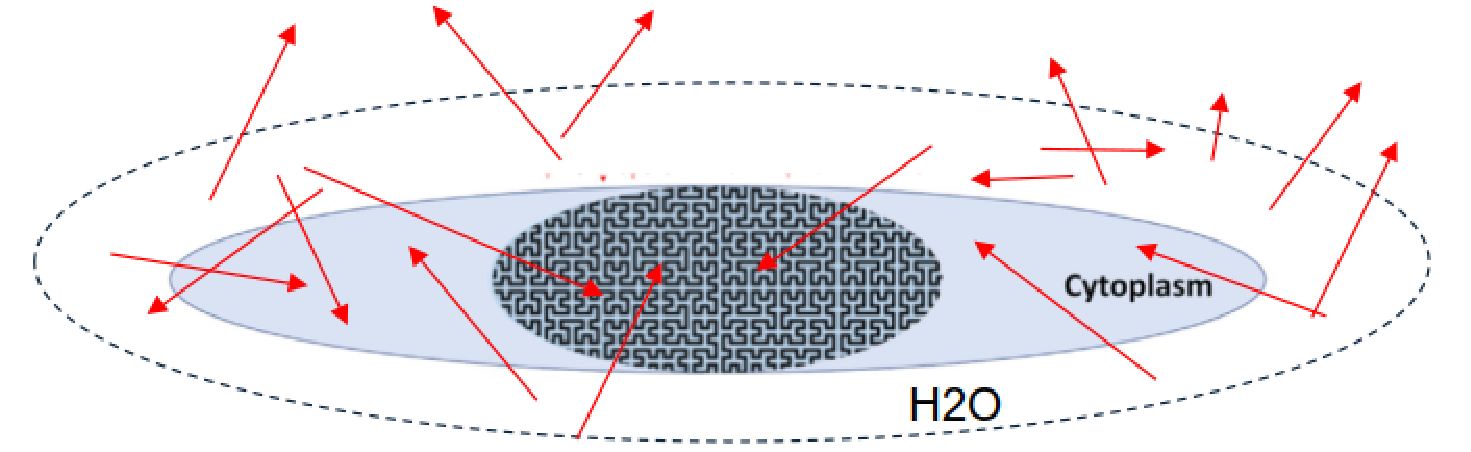}
    \caption{A sketch of the external particles source surrounding the cell}
    \label{fig:extSource}
\end{figure}

Emitted particles were initially confined outside the cell to specifically evaluate the contribution from the surrounding region. Although this configuration reduces the direct contribution from boron reactions occurring within the cell, it is essential for properly assessing the role of particles—especially protons—originating in the extracellular space.
The Figure~\ref{fig:extSource} presents a slice of the cell, where the dotted lines represent the ellipsoid used as the particle source.

\subsection{Calculation of the induced DNA damage}
In this work, radiation-induced DNA damage was quantified by explicitly considering both the complex single-strand breaks (SSB${_+}$ and 2SSB) and the total double-strand breaks (DSB$_{tot}$). This approach is supported by previous experimental studies comparing $\gamma$H2AX formation with assays that detect both DSBs and SSBs~\cite{yu2006comparative,nikolova2017genotoxicity}. These studies demonstrated that $\gamma$H2AX signals correlate not only with canonical DSBs but also with markers responsive to SSBs or other non-DSB lesions. In addition, recent mechanistic investigations have shown that alterations in DNA repair pathways may promote the conversion of SSBs into secondary DSBs, thereby increasing the overall complexity of the initial damage~\cite{polyzos2024base}. As a consequence, $\gamma$H2AX foci should be interpreted as the result of an integrated cellular response to heterogeneous DNA lesions rather than a direct measure of DSB induction alone. On this basis, both complex SSBs and DSBs were considered as results of Geant4-DNA simulations to enable a meaningful comparison between computational predictions and $\gamma$H2AX-based experimental observations.

Furthermore, for an overall assessment of the radiobiological damage produced by the mixed BNCT radiation field, it was necessary to combine the results obtained by all the individual simulations. Each simulation represents the contribution of a specific field component, requiring the application of distinct weighting factors. The output file for a single simulation returns damage information as the number of SSB${_+}$, 2SSB  and DSB$_{tot}$ relative to the number of primary particles simulated. However, the main goal was to correlate biological damage with the number of neutron capture events characteristic of BNCT, therefore the results are expressed in terms of a quantity proportional to the dose, obtained by normalizing the damage yield by the irradiation time, the reactor power, and the mass of the irradiated volume. This approach allows for a direct correlation between microscopic DNA damage and the number of BNCT source particles, rather than focusing solely on absolute dosimetric quantities.
The weighted contributions were then summed to obtain a global estimate of DNA damage, expressed in terms of complex SSBs and DSBs per source particle. This methodology enables the connection of simulation results obtained under heterogeneous source conditions to a quantitative framework consistent with experimentally measured DNA damage yields.

\section{Results \& Discussion}\label{Results}

Using the modified 'moleculardna' application, a preliminary quantitative evaluation of the radiobiological DNA damage induced by BNCT irradiation in a human cell model was obtained. The relevant scored quantities extracted from the simulation outputs were the yields of SSB${_+}$, 2SSB, and DSB$_{tot}$ produced in each run.

Table~\ref{tab:damage_result} reports these DNA damage yields normalized to the number of simulated primary particles. This normalization allows a direct comparison of the DNA damage induced by particles generated in different cellular regions and in the surrounding extracellular environment.

\begin{table}[htbp]
\centering
\caption{Results of the Geant4-DNA simulations are summarized for each particle type and cellular region. DNA damage yields (in $primaries^{-1}$) obtained from individual simulations for each particle type and cellular region. SSB${_+}$ and 2SSB indicate complex single-strand breaks, while DSB$_\text{tot}$ represents the sum of DSB, DSB$_{+}$, and DSB$_{++}$}.
\label{tab:damage_result}
\begin{tblr}{colspec={|X[1.2,c,m]|X[2,c,m]|X[3,c,m]|X[3,c,m]|X[3,c,m]|}, hlines, width=\linewidth}
Particle & Region & (SSB$_{+}$ $\pm$ $\sigma$)$/primaries$ & (2SSB $\pm$ $\sigma$)$/primaries$  & (DSB$_{tot}$ $\pm$ $\sigma$)$/primaries$ \\
$\alpha$ & Nucleus  & 3.8191 $\pm$ 0.2016 & 6.4787 $\pm$ 0.2625 & 10 $\pm$ 0.3262 \\ [3pt]
Li & Nucleus & 2.5326 $\pm$ 0.1659 & 4.2065 $\pm$ 0.2138 & 7.0978 $\pm$ 0.2778 \\ [3pt]
$\alpha$ & Cytoplasm & 0.2534 $\pm$ 0.0105 & 0.4561 $\pm$ 0.0141 & 0.9283 $\pm$ 0.0201 \\ [3pt]
Li & Cytoplasm & 0.0966 $\pm$ 0.0072 & 0.1500 $\pm$ 0.0089 & 0.1634 $\pm$ 0.0085 \\ [3pt]
$\alpha$ & Extra-cell & 0.0173 $\pm$ 0.0011 & 0.02584 $\pm$ 0.0013 & 0.0330 $\pm$ 0.0015 \\ [3pt]
Li & Extra-cell  & 0.0584 $\pm$ 0.0063 & 0.0731 $\pm$ 0.0070 & 0.0691 $\pm$ 0.0068 \\ [3pt]
p & Whole volume & 0.1729 $\pm$ 0.0086 & 0.2625 $\pm$ 0.0106 & 0.1690 $\pm$ 0.0085 \\ [3pt]
\end{tblr}
\end{table}

In Table~\ref{tab:damage_result}, the results of the Geant4-DNA simulations are summarized for each particle type and cellular region. The first column indicates the type of particle considered in the simulations, while the second column specifies the subcellular volume in which the particles were generated. For both $\alpha$ particles and lithium ions, the simulations were performed at the characteristic energies emitted by the BNCT neutron capture reaction. Additionally, protons with an energy of 0.583 MeV, produced as secondary particles from thermal neutron capture on nitrogen, were also simulated. These protons are generated both inside the cell and outside of it; this extended volume is indicated in the table as "Whole volume". This choice ensures that the simulated DNA damage reflects the actual physical conditions of the experimental irradiation.

For both $\alpha$ particles and lithium ions, the highest DNA damage yields are observed when the particles originate within the nucleus, reflecting the direct interaction of these high-LET particles with the sensitive target.  When the same particles are simulated in the cytoplasm, the yields decrease, reflecting the reduced probability of nuclear DNA interactions. When particles are generated outside the cell, the DSB yield drops further, highlighting the strong spatial dependence of BNCT-induced DNA damage. In particular, lithium ions generated in the extracellular region produced significantly lower damage, primarily due to their extremely short range and energy loss before reaching the nuclear volume. The high SSB yield, combined with a relatively lower DSB production for protons suggests a more spatially distributed energy deposition pattern compared to the more localized tracks of BNCT heavy ions.
The simulation output provides the calculation of the standard error of the mean; however this may underestimate the true statistical fluctuations for discrete DNA damage events. Therefore, a Poisson-based approach was adopted, calculating the uncertainty as the square root of the observed number of events for each damage class. This ensures a conservative and physically realistic estimate of statistical errors, particularly for low-yield events.

From the results presented in Table~\ref{tab:damage_result} it is evident that the most significant radiobiological damage is driven by $\alpha$ particles generated within the nucleus after the neutron capture reaction. In particular, $\alpha$ particles in the nucleus produce a DSB$_{tot}$ yield of 10~$\pm$~0.33 per primary, compared to 7.10~$\pm$~0.28 for lithium ions in the same region. Values below 1 per primary are detected when particles are generated in the cytoplasm or in the extracellular region. This result is consistent with previous studies~\cite{marcaccio2026unraveling}, which have shown that boron tends to accumulate in the nucleus at a concentration approximately twice that found in the cytoplasm, producing about three times more DSBs. Furthermore, although protons are generated simultaneously in all regions of the cell due to nitrogen capture, their individual contribution to DNA damage is considerably lower than that of boron-derived heavy ions.

As described above, to derive a global assessment of DNA damage and allow a realistic comparison with experimental data, the simulation outputs were normalized to the number of source particles. For each particle type, the DNA damage per primary event was weighted using the specific reaction rates for each component, reported by Bortolussi et al.~\citealp{bortolussi2018neutron}.
The total DNA damage yield was obtained by summing the individual contributions of SSB${_+}$, 2SSB and DSB$_{tot}$. 

Specifically, the raw output was first normalized by the number of simulated primaries to obtain the damage yield per track. 
To properly reproduce the experimental conditions, the relevant quantitative parameters—already introduced and summarized in Table~\ref{tab1}-were taken into account. Furthermore, since particles are produced in different cellular regions, the corresponding volumes were included in the calculation. Using the semi-axes of the two ellipsoids defining the cell geometry, the nuclear volume and the cytoplasmic volume were determined.
By combining these geometric factors with the reaction rates and boron biodistribution weights, the contributions from all particle types and cellular regions were integrated. Table~\ref{tab:combined_weighted} reports three combinations of damage yields: DSB$_{tot}$ + SSB$_{+}$, SSB$_{+}$ + 2SSB + DSB$_{tot}$ and DSB$_{tot}$ alone. The rationale for reporting these different combinations stems from the understanding that while the cellular response is primarily driven by DSBs, the total lesion complexity significantly influences the final biological outcome.  

\begin{table}[htbp]
\centering
\caption{Final weighted DNA damage results per 0.5 Gy dose. The last row presents the weighted sum of all components, taking into account their relative contributions within the BNCT irradiation field.}
\begin{tblr}{
    colspec={|X[1.5,c,m]|X[2,c,m]|X[3,c,m]|X[3,c,m]|X[3,c,m]|X[3,c,m]|}, 
    hlines, 
    width=\linewidth,
    cell{9}{1} = {c=2}{}}
Particle & Region & DSB$_{tot}$ $\pm$ $\sigma$ & (DSB$_{tot}$ + SSB$_{+}$) $\pm$ $\sigma$ & (DSB$_{tot}$ + SSB$_{+}$ + 2SSB) $\pm$ $\sigma$ \\ [3pt]
$\alpha$ & Nucleus   & 5.911  $\pm$ 0.193  & 8.169  $\pm$ 0.227 & 11.999 $\pm$ 0.275 \\ [3pt]
Li       & Nucleus   & 4.196 $\pm$ 0.164  & 5.693  $\pm$ 0.191 & 8.180  $\pm$ 0.229 \\ [3pt]
$\alpha$ & Cyto      & 0.396 $\pm$ 0.009  & 0.5044  $\pm$ 0.010 & 0.474  $\pm$ 0.011 \\ [3pt]
Li       & Cyto      & 0.070 $\pm$ 0.004  & 0.095  $\pm$ 0.004 & 0.175  $\pm$ 0.005 \\ [3pt]
$\alpha$ & Extracell & 0.019 $\pm$ 0.001  & 0.029  $\pm$ 0.001 & 0.044  $\pm$ 0.001 \\ [3pt]
Li       & Extracell & 0.040 $\pm$ 0.004  & 0.074  $\pm$ 0.005 & 0.117  $\pm$ 0.007 \\ [3pt]
p  & Whole volume & 0.896 $\pm$ 0.045  & 1.812  $\pm$ 0.064 & 3.204  $\pm$ 0.085 \\ [3pt]
\hline
\textbf{Weighted sum} &  & 11.5 $\pm$ 0.3 & 16.4 $\pm$ 0.3 & 24.2 $\pm$ 0.4 \\ [3pt]
\hline
\end{tblr}%
\label{tab:combined_weighted}
\end{table}
 
Results presented in table \ref{tab:combined_weighted} show that contributions from particles generated in the extracellular region are minimal, consistent with the low probability of inducing nuclear DNA damage at these distances. Secondary protons contribute only moderately, due to their lower LET compared to the direct products of the BNCT reaction.
The last row of the table reports the weighted sum of all contributions, providing an overall estimate of DNA damage that integrates all particle types and cellular regions. These combined results represent the total DNA damage expected under BNCT irradiation conditions and offer a quantitative reference for comparison with experimental data.

While the current literature does not definitively establish which calculation method is the most appropriate for direct comparison with the experimental biological endpoin g-H2AX foci \cite{CALDECOTT2022733, Zhang2024}, this final analysis demonstrates that the computational results are highly comparable with experimental observations, particularly when statistical uncertainties are considered. Since it is not possible to identify a priori which damage aggregation scenario most accurately mirrors the experimental conditions, the realistic outcome is expected to lie within the range defined by these three combinations: 11.5, 16.4, and 24.2 lesions per cell.

In this first phase of the work, the contribution of secondary electrons was not included in the final damage estimation. Preliminary evaluations suggest that their contribution is relatively small, on the order of approximately 0.5–1 DSB per cell. However, a rigorous estimation requires dedicated simulations and improved statistical sampling, which were not yet feasible within the present simulation setup. The inclusion of electron-induced damage will be addressed in future developments of this work.

The reported uncertainties account only for the statistical fluctuations and do not include possible systematic contributions. As a consequence, they are expected to underestimate the total uncertainty associated with the model, which explains the relatively narrow confidence intervals obtained. Sources of systematic uncertainty, such as the precision of the cross-section data, geometric simplifications, and biological weighting factors, could further impact the overall variance of the final results.

In order to establish adequate statistics, each simulation set-up was repeated several times using different initial random seeds, progressively increasing the cumulative number of independent particle histories until further increases did not produce significant variations in the results. 
Specifically, a convergence threshold was defined where fluctuations in the scored quantities were on the order of 10\% or less. Once this level of stability was achieved, the results were considered to be statistically converged and representative of the physical processes being modeled, rather than being artifacts of stochastic sampling.

The results obtained suggest that the modified models developed here can be effectively used in future studies to bridge the gap between microdosimetry and clinical BNCT outcomes. Furthermore, these enhanced capabilities will be included in a future release of the Geant4 toolkit, providing the scientific community with a validated framework for simulating complex cellular irradiation.

\section{Conclusions}
BNCT represents a promising therapeutic modality for the treatment of radioresistant tumors, as it is a minimally invasive therapy that leverages biological selectivity rather than relying solely on beam selectivity. The principle of this binary therapy is based on the selective accumulation of boron compounds inside tumor cells and on the subsequent production of high-LET particles following thermal neutron capture reactions. These particles exhibit a range comparable to a single cell diameter, leading to highly localized and complex DNA damage within the targeted volume while sparing surrounding healthy tissue.

This aimed to provide a mechanistic prediction of BNCT-induced DNA damage at the cellular level by explicitly accounting for boron's spatial distribution and for the specific site of particle origin within distinct cellular regions, which has never done before with similar accuracy. To achieve this, Monte Carlo track-structure simulations were performed using the Geant4-DNA framework, enabling detailed modeling of particle transport and radiation-induced damage processes at the nanoscale.

A primary objective of this study was to address a limitation common in previous BNCT simulation studies, which often assumed uniform particle production or did not explicitly distinguish between different cellular regions~\cite{selva2024microdosimetry, vohradsky2019evaluation, burmeister2001miniature}. 
In this study, three distinct source configurations were simulated, corresponding to particle generation in the nucleus, cytoplasm, and extracellular environment. 
Our results indicate that the dominant contribution to DNA damage arises from particles generated within the nucleus, confirming the critical role of nuclear-targeted boron delivery. While contributions from the cytoplasm remain relevant, extracellular particle production resulted in significantly lower DNA damage. This is due to the finite range of the secondary particles, which reduces the probability of them reaching the nuclear volume with sufficient residual energy to induce complex lesions.
These findings underline the importance of high-fidelity biodistribution modeling when estimating the biological effectiveness of BNCT.

By integrating simulation outputs with reaction rates, irradiation parameters, and boron biodistribution weights, weighted estimation of the total initial DNA damage per cell was obtained.  
A quantitative comparison between these results and experimental data shows that the DSB$_{tot}$ + SSB$_{+}$ combination leads to a discrepancy of less than 15$\%$, representing a slight underestimation of the observed foci. Conversely, including 2SSB results in an overestimation of approximately 30\%.
This spread suggests that the experimental value is effectively bracketed by these two damage aggregation scenarios, highlighting the critical role of damage classification in the interpretation of DNA lesion yields. 
 
A primary source of uncertainty in the model used in this study is related to the simplified geometric schematization of the cellular target within the simulations, which does not fully capture the morphological complexity of the cells used in the experimental setup. 
Furthermore, another significant source of uncertainty that should be considered in the present framework is related to the nuclear cross sections employed in the simulation, particularly those associated with lithium production channels. In BNCT, the $^{10}$B(n,$\alpha$)$^{7}$Li reaction plays a central role, and the accurate modeling of the secondary charged particles is directly dependent on the reliability of the underlying cross-section data.
The simulations for this work were performed using the Geant4 toolkit version 11.3.1. A recent study~\cite{d2024lithium} presented the implementation of an updated set of lithium cross sections. It was shown that the use of a comprehensive and more detailed set of low-energy cross sections has significant effects, resulting in important differences from previous simulation results at the microdosimetric and nanodosimetric scales. Because these updates had not yet been released at the time of this work, standard cross sections were used. Therefore, the results reported here must be interpreted in light of these limitations.

Despite these simplifications, the experimental reference data fall in between the calculated damage yields in the different aggregation scenario, providing a benchmark for the proposed model. Future iterations will further refine this framework by incorporating updated Lithium cross-section data and high-fidelity morphological details, in parallel with specified experimental conditions for direct comparison, thereby narrowing the gap between simulated predictions and realistic irradiation scenarios.

Overall, this study provides a first innovative model that can provide reliable predictions of BNCT-induced DNA damage. The methodology developed here can be extended to incorporate more realistic cellular geometries, complex boron biodistribution models, and patient-specific irradiation conditions. From this perspective, by considering that this is the first time that a combined simulation and estimation of DNA damage, including complexity, has been performed so extensively for the implementation of BNCT, the proposed approach can serve as a predictive tool to strengthen the link between boron biodistribution and biological efficacy, potentially improving the accuracy of treatment planning. The developed code will be available as an example in the next release of Geant-DNA.

In conclusion, these results contribute to bridging the gap between microdosimetric simulations and clinically relevant BNCT biological effectiveness, supporting the development of biologically optimized strategies that move beyond traditional dosimetry toward personalized neutron capture therapy.

\section*{References}
\bibliographystyle{elsarticle-num} 
\bibliography{biblio-new}

@ARTICLE{Zhang2024,
    
AUTHOR={Zhang, Chencheng  and Liu, Jibin  and Wu, Jun  and Ranjan, Kamakshi  and Cui, Xiaopeng  and Wang, Xingdan  and Zhang, Dianzheng  and Zhu, Shudong },
           
TITLE={Key molecular DNA damage responses of human cells to radiation},
          
JOURNAL={Frontiers in Cell and Developmental Biology},
          
VOLUME={Volume 12 - 2024},
  
YEAR={2024},
  
URL={https://www.frontiersin.org/journals/cell-and-developmental-biology/articles/10.3389/fcell.2024.1422520},
  
DOI={10.3389/fcell.2024.1422520},
  
ISSN={2296-634X}}

@article{CALDECOTT2022733,
title = {DNA single-strand break repair and human genetic disease},
journal = {Trends in Cell Biology},
volume = {32},
number = {9},
pages = {733-745},
year = {2022},
issn = {0962-8924},
doi = {https://doi.org/10.1016/j.tcb.2022.04.010},
url = {https://www.sciencedirect.com/science/article/pii/S0962892422001155},
author = {Keith W. Caldecott}
}

@article{Chatzipapas2025e70089,
author = {Chatzipapas, Konstantinos P. and Papachristou, Konstantinos and Visvikis, Dimitris and Incerti, Sebastien and Hazle, John D. and Kagadis, George C.},
title = {In silico assessment of cellular damage from Lu-177, Ac-225, and Pb-212 therapeutic radionuclides},
journal = {Medical Physics},
volume = {52},
number = {11},
pages = {e70089},
doi = {https://doi.org/10.1002/mp.70089},
url = {https://aapm.onlinelibrary.wiley.com/doi/abs/10.1002/mp.70089},
eprint = {https://aapm.onlinelibrary.wiley.com/doi/pdf/10.1002/mp.70089},
year = {2025}
}

@article{Nikjoo20163,
title = {Perspectives in radiation biophysics: From radiation track structure simulation to mechanistic models of DNA damage and repair},
journal = {Radiation Physics and Chemistry},
volume = {128},
pages = {3-10},
year = {2016},
note = {Radiation Physics and Chemistry of Biomolecules. Recent developments},
issn = {0969-806X},
doi = {https://doi.org/10.1016/j.radphyschem.2016.05.005},
url = {https://www.sciencedirect.com/science/article/pii/S0969806X16301463},
author = {H. Nikjoo and R. Taleei and T. Liamsuwan and D. Liljequist and D. Emfietzoglou}
}

@article{Chatzipapas2024104839,
  title = {Development of a novel computational technique to create DNA and cell geometrical models for Geant4-DNA},
  journal = {Physica Medica},
  volume = {127},
  pages = {104839},
  month = {october},
  year = {2024},
  issn = {1120-1797},
  doi = {10.1016/j.ejmp.2024.104839},
  url = {https://www.sciencedirect.com/science/article/pii/S1120179724010962},
  author = {Konstantinos P. Chatzipapas and Hoang Ngoc Tran and Milos Dordevic and Dousatsu Sakata and Sebastien Incerti and Dimitris Visvikis and Julien Bert},
}

@article{fukuda2021response,
  title={Response of normal tissues to boron neutron capture therapy (BNCT) with 10B-borocaptate sodium (BSH) and 10B-paraboronophenylalanine (BPA)},
  author={Fukuda, Hiroshi},
  journal={Cells},
  volume={10},
  number={11},
  pages={2883},
  year={2021},
  publisher={MDPI}
}

@article{Chatzipapas13022023,
  author = {Chatzipapas, Konstantinos P. and Tran, Ngoc Hoang and Dordevic, Milos and Zivkovic, Sara and Zein, Sara and Shin, Wook-Geun and Sakata, Dousatsu and Lampe, Nathanael and Brown, Jeremy M. C. and Ristic-Fira, Aleksandra and Petrovic, Ivan and Kyriakou, Ioanna and Emfietzoglou, Dimitris and Guatelli, Susanna and Incerti, Sébastien},
  title = {Simulation of DNA damage using Geant4-DNA: an overview of the “molecularDNA” example application},
  journal = {Precision Radiation Oncology},
  volume = {7},
  number = {1},
  pages = {4-14},
  doi = {10.1002/pro6.1186},
  url = {https://onlinelibrary.wiley.com/doi/abs/10.1002/pro6.1186},
  month = {february},  
  year = {2023}
}

@article{suzuki2020boron,
  title={Boron neutron capture therapy (BNCT): a unique role in radiotherapy with a view to entering the accelerator-based BNCT era},
  author={Suzuki, Minoru},
  journal={International journal of clinical oncology},
  volume={25},
  number={1},
  pages={43--50},
  year={2020},
  publisher={Springer}
}

@article{murilla2025boron,
  title={Boron delivery agents in BNCT: A mini review of current developments and emerging trends},
  author={Murilla, Rolemae M and Edilo, Gladys G and Budlayan, Marco Laurence M and Auxtero Jr, Eulogio S},
  journal={Nano TransMed},
  volume={4},
  pages={100081},
  year={2025},
  publisher={Elsevier}
}

@article{marcaccio2025towards,
  title={Towards an adequate description of the dose-response relationship in BNCT of glioblastoma multiforme},
  author={Marcaccio, Barbara and Crepaldi, Marco and Postuma, Ian and Simeone, Erica and Guidi, Claretta and Fatemi, Setareh and Ramos, Ricardo Luis and Vercesi, Valerio and Ferrari, Cinzia and Cansolino, Laura and others},
  journal={Medical Physics},
  volume={52},
  number={4},
  pages={2606--2617},
  year={2025},
  publisher={Wiley Online Library}
}

@article{teng2023correcting,
  title={Correcting for the heterogeneous boron distribution in a tumor for BNCT dose calculation},
  author={Teng, Yi-Chiao and Chen, Jiang and Zhong, Wan-Bing and Liu, Yuan-Hao},
  journal={Scientific Reports},
  volume={13},
  number={1},
  pages={15741},
  year={2023},
  publisher={Nature Publishing Group UK London}
}

@article{sato2018microdosimetric,
  title={Microdosimetric modeling of biological effectiveness for boron neutron capture therapy considering intra-and intercellular heterogeneity in 10B distribution},
  author={Sato, Tatsuhiko and Masunaga, Shin-ichiro and Kumada, Hiroaki and Hamada, Nobuyuki},
  journal={Scientific reports},
  volume={8},
  number={1},
  pages={988},
  year={2018},
  publisher={Nature Publishing Group UK London}
}

@article{jin2022review,
  title={A review of boron neutron capture therapy: Its history and current challenges},
  author={Jin, Will H and Seldon, Crystal and Butkus, Michael and Sauerwein, Wolfgang and Giap, Huan B},
  journal={International journal of particle therapy},
  volume={9},
  number={1},
  pages={71--82},
  year={2022},
  publisher={Elsevier}
}

@article{bortolussi2007thermal,
  title={Thermal neutron irradiation field design for boron neutron capture therapy of human explanted liver},
  author={Bortolussi, Silva and Altieri, Saverio},
  journal={Medical physics},
  volume={34},
  number={12},
  pages={4700--4705},
  year={2007},
  publisher={Wiley Online Library}
}

@article{yu2006comparative,
  title={A comparative study of using comet assay and $\gamma$H2AX foci formation in the detection of N-methyl-N'-nitro-N-nitrosoguanidine-induced DNA damage},
  author={Yu, Yanke and Zhu, Wen and Diao, Huiling and Zhou, Chunxian and Chen, Fanqing F and Yang, Jun},
  journal={Toxicology In Vitro},
  volume={20},
  number={6},
  pages={959--965},
  year={2006},
  publisher={Elsevier}
}

@article{nikolova2017genotoxicity,
  title={Genotoxicity testing: Comparison of the $\gamma$H2AX focus assay with the alkaline and neutral comet assays},
  author={Nikolova, Teodora and Marini, Federico and Kaina, Bernd},
  journal={Mutation Research/Genetic Toxicology and Environmental Mutagenesis},
  volume={822},
  pages={10--18},
  year={2017},
  publisher={Elsevier}
}

@article{polyzos2024base,
  title={Base excision repair and double strand break repair cooperate to modulate the formation of unrepaired double strand breaks in mouse brain},
  author={Polyzos, Aris A and Cheong, Ana and Yoo, Jung Hyun and Blagec, Lana and Toprani, Sneh M and Nagel, Zachary D and McMurray, Cynthia T},
  journal={Nature Communications},
  volume={15},
  number={1},
  pages={7726},
  year={2024},
  publisher={Nature Publishing Group UK London}
}

@article{coderre1999radiation,
  title={The radiation biology of boron neutron capture therapy},
  author={Coderre, Jeffrey A and Morris, Gerard M},
  journal={Radiation research},
  volume={151},
  number={1},
  pages={1--18},
  year={1999},
  publisher={Radiation Research Society}
}

@article{carter2018complex,
  title={Complex DNA damage induced by high linear energy transfer alpha-particles and protons triggers a specific cellular DNA damage response},
  author={Carter, Rachel J and Nickson, Catherine M and Thompson, James M and Kacperek, Andrzej and Hill, Mark A and Parsons, Jason L},
  journal={International Journal of Radiation Oncology* Biology* Physics},
  volume={100},
  number={3},
  pages={776--784},
  year={2018},
  publisher={Elsevier}
}

@article{pedrosa2025neutron,
  title={Neutron relative biological effectiveness factors in boron neutron capture therapy: Estimation of their values from the secondary charged particles and evaluation of weighted kerma factors for a standard tissue},
  author={Pedrosa-Rivera, Mar{\'\i}a and Praena, J and Ruiz-Ruiz, C and Ruiz-Maga{\~n}a, MJ and Porras, I},
  journal={Applied Radiation and Isotopes},
  volume={219},
  pages={111722},
  year={2025},
  publisher={Elsevier}
}

@article{monti2023optimizing,
  title={Optimizing boron neutron capture therapy (BNCT) to treat cancer: an updated review on the latest developments on boron compounds and strategies},
  author={Monti Hughes, Andrea and Hu, Naonori},
  journal={Cancers},
  volume={15},
  number={16},
  pages={4091},
  year={2023},
  publisher={MDPI}
}

@article{morris1994response,
  title={Response of rat skin to boron neutron capture therapy with p-boronophenylalanine or borocaptate sodium},
  author={Morris, Gerard M and Coderre, Jeffrey A and Hopewell, John W and Micca, Peggy L and Rezvani, Mohi},
  journal={Radiotherapy and Oncology},
  volume={32},
  number={2},
  pages={144--153},
  year={1994},
  publisher={Elsevier}
}

@article{coderre1997boron,
  title={Boron neutron capture therapy for glioblastoma multiforme using p-boronophenylalanine and epithermal neutrons: Trial design and early clinical results},
  author={Coderre, Jeffrey A and Elowitz, Eric H and Chadha, Manjeet and Bergland, Richard and Capala, Jacek and Joel, Darrel D and Liu, Hungyuan B and Slatkin, Daniel N and Chanana, Arjun D},
  journal={Journal of neuro-oncology},
  volume={33},
  number={1},
  pages={141--152},
  year={1997},
  publisher={Springer}
}

@article{portu2016experimental,
  title={Experimental set up for the irradiation of biological samples and nuclear track detectors with UV C},
  author={Portu, Agustina Mariana and Rossini, Andr{\'e}s Eugenio and Gadan, Mario Alberto and Bernaola, Omar Alberto and Thorp, Silvia In{\'e}s and Curotto, Paula and Pozzi, Emiliano C{\'e}sar and Cabrini, R{\'o}mulo Luis and Saint Martin, Gisela},
  journal={Reports of Practical Oncology and Radiotherapy},
  volume={21},
  number={2},
  pages={129--134},
  year={2016}
}

@article{portu2015inter,
  title={Inter-comparison of boron concentration measurements at INFN-University of Pavia (Italy) and CNEA (Argentina)},
  author={Portu, Agustina and Postuma, Ian and Gadan, Mario Alberto and Saint Martin, Gisela and Olivera, Mar{\'\i}a Silvina and Altieri, Saverio and Protti, Nicoletta and Bortolussi, Silva},
  journal={Applied Radiation and Isotopes},
  volume={105},
  pages={35--39},
  year={2015},
  publisher={Elsevier}
}

@article{portu2023enhanced,
  title={Enhanced Resolution of Neutron Autoradiography with UV-C Sensitization to Study Boron Microdistribution in Animal Models},
  author={Portu, Agustina Mariana and Espain, Mar{\'\i}a Sol and Thorp, Silvia In{\'e}s and Trivillin, Ver{\'o}nica Andrea and Curotto, Paula and Monti Hughes, Andrea and Pozzi, Emiliano C{\'e}sar Cayetano and Garabalino, Marcela Alejandra and Palmieri, M{\'o}nica Alejandra and Granell, Pablo Nicol{\'a}s and others},
  journal={Life},
  volume={13},
  number={7},
  pages={1578},
  year={2023},
  publisher={MDPI}
}

@article{chandra2008quantitative,
  title={Quantitative subcellular imaging of boron compounds in individual mitotic and interphase human glioblastoma cells with imaging secondary ion mass spectrometry (SIMS)},
  author={Chandra, S and Tjarks, W and Lorey, DR and Barth, RF},
  journal={Journal of Microscopy},
  volume={229},
  number={1},
  pages={92--103},
  year={2008},
  publisher={Wiley Online Library}
}

@article{wu2025optimization,
  title={Optimization of subcellular boron distribution measurement using UV-C imprint and neutron autoradiography in boron neutron capture therapy},
  author={Wu, Yan and Shu, Diyun and Geng, Changran and Postuma, Ian and Tang, Xiaobin and Liu, Yuan-Hao},
  journal={Radiation Measurements},
  volume={181},
  pages={107351},
  year={2025},
  publisher={Elsevier}
}

@article{marcaccio2026unraveling,
  title={Unraveling the role of boron microdistribution in BNCT dosimetry of glioblastoma multiforme: combined theoretical and experimental insights},
  author={Marcaccio, Barbara and Portu, Agustina Mariana and Santa Cruz, Gustavo A and Fiore, Luciano and Gadan, Mario Alberto and Olivera, Mar{\'\i}a Silvina and Policastro, Luc{\'\i}a and Pozzi, Emiliano C and Thorp, Silvia In{\'e}s and Curotto, Paula and others},
  journal={Physics in Medicine and Biology},
  year={2026}
}

@article{viegas2021detailed,
  title={Detailed dosimetry calculation for in-vitro experiments and its impact on clinical BNCT},
  author={Viegas, Ana Mail{\'e}n Dattoli and Postuma, Ian and Bortolussi, Silva and Guidi, Claretta and Riback, Jessica Sof{\'\i}a and Provenzano, Lucas and Marcaccio, Barbara and Rossini, Andr{\'e}s Eugenio and Ferrari, Cinzia and Cansolino, Laura and others},
  journal={Physica Medica},
  volume={89},
  pages={282--292},
  year={2021},
  publisher={Elsevier}
}

@mastersthesis{Fede2024invitro,
  title        = {In vitro and in silico radiobiological characterization of DNA damage induced by Boron-Neutron Capture Therapy (BNCT)},
  author       = {F. Fede},
  school       = {University of Naples},
  type         = {MSc Physics Thesis},
  year         = {2023},
  address      = {Naples, Italy}
}

@book{IAEA-TecDoc2023,
author={AA.VV.},
  title={Advances in Boron Neutron Capture Therapy},
  series={TECDOC Series},
  year={2023},
  publisher={INTERNATIONAL ATOMIC ENERGY AGENCY},
  address={Vienna}
}

@article{d2024lithium,
  title={Lithium inelastic cross-sections and their impact on micro and nano dosimetry of boron neutron capture},
  author={D-Kondo, Naoki and Ortiz, Ramon and Faddegon, Bruce and Incerti, Sebastien and Tran, HN and Francis, Z and Moreno Barbosa, Eduardo and Schuemann, Jan and Ramos-M{\'e}ndez, Jos{\'e}},
  journal={Physics in Medicine \& Biology},
  volume={69},
  number={14},
  pages={145016},
  year={2024},
  publisher={IOP Publishing}
}

@article{selva2024microdosimetry,
  title={Microdosimetry for BNCT: First measurements at different site sizes},
  author={Selva, A and Bianchi, A and Bellan, L and Fagotti, E and Pisent, A and Conte, V},
  journal={Radiation Measurements},
  volume={178},
  pages={107298},
  year={2024},
  publisher={Elsevier}
}

@article{vohradsky2019evaluation,
  title={Evaluation of silicon based microdosimetry for boron neutron capture therapy quality assurance},
  author={Vohradsky, James and Guatelli, Susanna and Davis, Jeremy A and Tran, Linh T and Rosenfeld, Anatoly B},
  journal={Physica Medica},
  volume={66},
  pages={8--14},
  year={2019},
  publisher={Elsevier}
}

@article{burmeister2001miniature,
  title={Miniature tissue-equivalent proportional counters for BNCT and BNCEFNT dosimetry},
  author={Burmeister, Jay and Kota, Chandrasekhar and Maughan, Richard L and Waker, Anthony J},
  journal={Medical physics},
  volume={28},
  number={9},
  pages={1911--1925},
  year={2001},
  publisher={Wiley Online Library}
}

@article{kumada2023,
    author = {Kumada, H. and Sakae, T. and Sakurai, H.},
    title = "{Current development status of accelerator-based neutron source for boron neutron capture therapy}",
    journal = {EPJ Techn Instrum},
    volume = {10},
    number = {18},
    year = {2023}
}

@article{nikjoo2006track,
  title={Track-structure codes in radiation research},
  author={Nikjoo, H and Uehara, S and Emfietzoglou, D and Cucinotta, FA},
  journal={Radiation Measurements},
  volume={41},
  number={9-10},
  pages={1052--1074},
  year={2006},
  publisher={Elsevier}
}

@article{international2004finishing,
  title={Finishing the euchromatic sequence of the human genome},
  author={International Human Genome Sequencing Consortium},
  journal={Nature},
  volume={431},
  number={7011},
  pages={931--945},
  year={2004},
  publisher={Nature Publishing Group UK London}
}

@article{lampe2018mechanistic,
  title={Mechanistic DNA damage simulations in Geant4-DNA part 1: A parameter study in a simplified geometry},
  author={Lampe, Nathanael and Karamitros, Mathieu and Breton, Vincent and Brown, Jeremy MC and Kyriakou, Ioanna and Sakata, Dousatsu and Sarramia, David and Incerti, S{\'e}bastien},
  journal={Physica Medica},
  volume={48},
  pages={135--145},
  year={2018},
  publisher={Elsevier}
}

@article{lampe2018mechanistic2,
  title={Mechanistic DNA damage simulations in Geant4-DNA Part 2: Electron and proton damage in a bacterial cell},
  author={Lampe, Nathanael and Karamitros, Mathieu and Breton, Vincent and Brown, Jeremy MC and Sakata, Dousatsu and Sarramia, David and Incerti, S{\'e}bastien},
  journal={Physica Medica},
  volume={48},
  pages={146--155},
  year={2018},
  publisher={Elsevier}
}

@article{shin2021geant4,
  title={A Geant4-DNA evaluation of radiation-induced DNA damage on a human fibroblast},
  author={Shin, Wook-Geun and Sakata, Dousatsu and Lampe, Nathanael and Belov, Oleg and Tran, Ngoc Hoang and Petrovic, Ivan and Ristic-Fira, Aleksandra and Dordevic, Milos and Bernal, Mario A and Bordage, Marie-Claude and others},
  journal={Cancers},
  volume={13},
  number={19},
  pages={4940},
  year={2021},
  publisher={MDPI}
}

@article{sakata2023prediction,
  title={Prediction of DNA rejoining kinetics and cell survival after proton irradiation for V79 cells using Geant4-DNA},
  author={Sakata, Dousatsu and Hirayama, Ryoichi and Shin, Wook-Geun and Belli, Mauro and Tabocchini, Maria A and Stewart, Robert D and Belov, Oleg and Bernal, Mario A and Bordage, Marie-Claude and Brown, Jeremy MC and others},
  journal={Physica Medica},
  volume={105},
  pages={102508},
  year={2023},
  publisher={Elsevier}
}

@article{sakata2021performance,
  title={Performance evaluation for repair of HSGc-C5 carcinoma cell using Geant4-DNA},
  author={Sakata, Dousatsu and Suzuki, Masao and Hirayama, Ryoichi and Abe, Yasushi and Muramatsu, Masayuki and Sato, Shinji and Belov, Oleg and Kyriakou, Ioanna and Emfietzoglou, Dimitris and Guatelli, Susanna and others},
  journal={Cancers},
  volume={13},
  number={23},
  pages={6046},
  year={2021},
  publisher={MDPI}
}

@article{elia2024fluorescence,
  title={Fluorescence In Situ Hybridization-Based Chromosome Aberration Analysis Unveils the Mechanistic Basis for Boron-Neutron Capture Therapy’s Radiobiological Effectiveness},
  author={Elia, Valerio Cosimo and Fede, Francesca and Bortolussi, Silva and Cansolino, Laura and Ferrari, Cinzia and Formicola, Emilia and Postuma, Ian and Manti, Lorenzo},
  journal={Applied Sciences},
  volume={14},
  number={3},
  pages={1171},
  year={2024},
  publisher={MDPI}
}

@article{bortolussi2018neutron,
  title={Neutron flux and gamma dose measurement in the BNCT irradiation facility at the TRIGA reactor of the University of Pavia},
  author={Bortolussi, S and Protti, N and Ferrari, M and Postuma, I and Fatemi, S and Prata, M and Ballarini, F and Carante, MP and Farias, R and Gonz{\'a}lez, Sara Josefina and others},
  journal={Nuclear Instruments and Methods in Physics Research Section B: Beam Interactions with Materials and Atoms},
  volume={414},
  pages={113--120},
  year={2018},
  publisher={Elsevier}
}

\end{document}